\documentclass[aps,pre,twocolumn,superscriptaddress,amsmath,amssymb,longbibliography]{revtex4-2}
\usepackage{graphicx}
\usepackage{bm}
\usepackage{mathtools}
\usepackage{hyperref}
\usepackage{orcidlink}
\hypersetup{
    colorlinks=true,
    linkcolor=blue,
    citecolor=blue,
    urlcolor=blue
}

\newcommand{\betaL}{\beta_{\mathrm{L}}}
\newcommand{\betainv}{\beta_{\mathrm{inv}}}
\newcommand{\Tinv}{T_{\mathrm{inv}}}
\newcommand{\TL}{T_{\mathrm{L}}}
\newcommand{\PL}{P_{\mathrm{L}}}
\newcommand{\Pout}{P_{\mathrm{out}}}
\newcommand{\Prev}{P_{\mathrm{rev}}}
\newcommand{\JL}{J_{\mathrm{L}}}
\newcommand{\JQpump}{J_{Q,\mathrm{pump}}}
\newcommand{\dWL}{\Delta W_{\mathrm{L}}}
\newcommand{\Sigmadot}{\dot{\Sigma}}
\newcommand{\Sigmaex}{\dot{\Sigma}_{\mathrm{ex}}}
\newcommand{\Sigmaclock}{\dot{\Sigma}_{\mathrm{clock}}}
\newcommand{\etaapp}{\eta_{\mathrm{app}}}
\newcommand{\etaII}{\eta_{\mathrm{II}}}
\newcommand{\muL}{\mu_{\mathrm{L}}}
\newcommand{\rhoL}{\rho_{\mathrm{L}}}
\newcommand{\rhoinc}{\rho_{\mathrm{inc}}}
\newcommand{\Tr}{\operatorname{Tr}}

\begin{document}

\title{Coherent Free Energy Makes Quantum Synchronization a Thermodynamic Resource}

\author{Nana Siddhartha\,\orcidlink{0000-0003-4257-4611}}\email{nana.siddhartha@savba.sk}
\affiliation{Institute of Physics, Slovak Academy of Sciences, D\'ubravsk\'a cesta 9, 845 11 Bratislava, Slovakia}
\affiliation{Department of Theoretical Physics, Comenius University, Bratislava, Slovakia}
\affiliation{Chennai Mathematical Institute, SIPCOT IT Park, Siruseri 603103, India}

\date{\today}

\begin{abstract}
Quantifying quantum synchronization in finite-dimensional systems often relies on phase-space quasiprobabilities or relative-entropy distances minimized over limit-cycle manifolds, which can obscure the direct physical cost and utility of coherence. We show that the coherent portion of the Helmholtz free energy, defined by comparing a phase-coherent quantum limit cycle against an incoherent state of the same mean energy at the latter's effective temperature, provides a direct, operational measure of quantum synchronization. Within finite-dimensional dynamics, sustaining coherent self-oscillation requires population inversion, placing the energy-matched incoherent reference at a negative effective temperature and giving the free-energy surplus a clear physical meaning as an extra contribution to its work function. This construction is faithful, phase-invariant, and strictly increasing with coherence at fixed energy, while emerging smoothly at the Hopf bifurcation without requiring variational optimization or basis-dependent dephasing maps. This measure also conveniently organizes the non-equilibrium thermodynamics of autonomous limit-cycle thermal machines and constraining how closely maximum coherence can be approached at finite dissipation.
\end{abstract}

\maketitle
\section{Introduction}
\label{sec:intro}

Synchronization is the tendency of oscillating systems to adjust their rhythms and lock onto a common phase or frequency. It is a central feature of far-from-equilibrium dynamics \cite{Strogatz2015,Pikovsky2001}. Over the past decade, a rich body of work has explored how this phenomenon carries over to open quantum systems, beginning with collective synchronization transitions and quantum van der Pol oscillators \cite{Lee2012,Lee2013}. Early studies showed how phase locking survives under quantum noise in bosonic and optomechanical settings \cite{Walter2014,Weiss2016}, while subsequent work revealed how energy quantization, Kerr nonlinearities, and squeezing reshape synchronization \cite{Lorch2017,Nigg2018}. In particular, squeezing and single-photon dissipation were shown to enhance synchronization deep in the quantum regime \cite{Sonar2018,Mok2020}.

To diagnose synchronization across diverse quantum platforms, researchers have introduced several complementary measures based on quadrature correlations, mutual information, and spin-spin correlations \cite{Mari2013,Ameri2015}. While spin correlations probe collective alignment \cite{Hush2015}, studies of bipartite systems have clarified the distinct roles of quantum discord and global entanglement in supporting local phase locking \cite{Giorgi2016,Bellomo2017}. At the same time, minimal finite-dimensional models demonstrated that a spin-1 unit is the smallest linear Lindblad system capable of supporting a limit cycle \cite{Roulet2018,Roulet2018b}. More recent theoretical advances have extended these ideas to topological oscillator lattices, Lie-algebraic phase reduction, and heterodyne trajectory diagnostics \cite{Waechtler2023,Setoyama2024}, alongside measurement-based perspectives and twin limit-cycle oscillators \cite{Setoyama2025,Kehrer2025}. Parallel work on continuous and boundary time crystals has uncovered exotic multi-spin synchronization and non-equilibrium phase transitions \cite{Cabot2024b,Solanki2024}, with direct applications to continuous quantum sensing and metrology \cite{Cabot2024a,Carollo2024}, as well as fundamental studies of quantum limit-cycle measurement \cite{Nadolny2026}.

On the experimental front, quantum synchronization has become an active, topical frontier across multiple platforms. Phase locking of a single trapped-ion qubit and mutual synchronization between two quantum van der Pol oscillators have been directly observed in trapped-ion setups \cite{Zhang2023,Liu2026}, complementing broader experimental progress in single-atom heat engines, spin flywheels, and superconducting quantum thermal circuits \cite{rossnagel2016,vonlindenfels2019}. These experimental realizations in trapped ions and circuit quantum electrodynamics demonstrate that both coherent limit-cycle dynamics and nanoscale heat and work currents are now accessible in the laboratory \cite{pekola2015,senior2020}.

Yet as the field has matured, a basic practical question has remained unsettled in finite-dimensional systems: how should we quantify synchronization when the oscillating state is a small Hilbert-space density matrix rather than a large classical-like phase-space distribution? In bosonic or large-spin oscillators, phase locking is often read off from Wigner or Husimi phase-space distributions \cite{Lee2013,Walter2014}. For qubits, qutrits, and other small quantum units, however, phase-space quasiprobabilities become broad and diffuse under quantum noise, making it harder to tell genuine phase-coherent oscillation apart from ordinary incoherent excitations. To provide a basis-independent quantifier, information-theoretic approaches have introduced geometric measures based on the relative entropy minimized over a family of unsynchronized limit-cycle reference states \cite{geom_sync_prr}. While mathematically clean, variational minimization over state manifolds can be cumbersome in practice, and a distance in state space does not by itself tell us how much useful work or thermodynamic cost is associated with synchronization.

This raises a natural question at the intersection of quantum synchronization and quantum thermodynamics. Grounded in the dynamical semigroup formulation of quantum heat engines and entropy production \cite{Alicki1979,spohn1978}, modern quantum thermodynamics has linked system-reservoir correlations and information processing directly to work extraction and dissipation \cite{Esposito2010,Parrondo2015}. Reviews of continuous quantum thermal machines and finite-time thermodynamic bounds highlight how coherence and non-equilibrium environments govern engine and refrigerator performance \cite{kosloff2014,delCampo2014}, a theme developed extensively across recent frameworks \cite{binder2018,mitchison2019}. Within this landscape, studies of nanoscale heat engines, many-body Markovian thermodynamics, finite heat baths, and thermokinetic uncertainty relations have underscored the need to track the energetic cost of coherence \cite{Jaseem2020b,Carollo2020}, especially in mesoscopic and finite-bath transport \cite{Prech2023,Ehrich2023}. Can synchronization in finite-dimensional quantum systems therefore be measured directly through a standard thermodynamic potential rather than a variational state-space distance?

The $U(1)$-covariant phase-bridge framework for finite-dimensional limit cycles makes this thermodynamic construction possible \cite{limitcycle2026}. Within this class of dynamics, sustaining persistent off-diagonal coherence on a limit-cycle attractor requires population inversion in the working medium. Because the energy spectrum of a finite-dimensional system is bounded from above, population inversion places the energy-matched diagonal reference state on the descending branch of the entropy-energy curve, assigning it a negative effective temperature \cite{negtemp_prxq}. Comparing the standard Helmholtz free energy of the incoherent reference state against that of the coherent limit cycle, evaluated at the reference temperature of the incoherent state, isolates the coherent free-energy surplus $\dWL$. This surplus measures the extra work potential stored in limit-cycle coherence without requiring variational minimization or auxiliary dephasing maps.

Building on this construction, the paper develops three main results that connect synchronization measurement to the thermodynamics of autonomous limit-cycle thermal machines:

\begin{enumerate}
    \item \emph{An operational free-energy measure of synchronization.} We show that the coherent Helmholtz free-energy surplus is faithful, invariant under $U(1)$ phase rotations, strictly increasing with coherence amplitude at fixed mean energy, and smooth in its onset across the Hopf bifurcation, while linking energy and entropy changes through a synchronization chemical potential.
    \item \emph{Coherence bounds.} We show that sustaining coherent self-oscillation through a dissipative phase-winding pump incurs an irreducible housekeeping entropy cost even without external thermal loads, and that approaching the maximum-coherence boundary at fixed inversion drives this housekeeping cost upward without bound.
    \item \emph{Entropic bookkeeping for limit-cycle thermal machines.} We apply the energy and entropy balance to qubit and qutrit cycles, showing how apparent efficiencies above unity arise when heat is drawn from a cold bath while preserving exact Second-Law and Carnot efficiency bounds.
\end{enumerate}

\paragraph*{Outline}
The rest of the paper is organized as follows. Section~\ref{sec:model} introduces the qubit and qutrit limit-cycle models, defines the effective temperatures on the limit-cycle manifold, and sets up the apparent-efficiency regime. Section~\ref{sec:measure} defines the coherent free-energy surplus, proves its measure properties, derives the differential thermodynamic identity, and examines its behavior near the Hopf bifurcation and under weak entrainment. Section~\ref{sec:thermo_apps} analyzes housekeeping clock entropy, the coherence-dissipation bound, and entropic bookkeeping for qubit and qutrit cycles. Section~\ref{sec:discussion} discusses the operational significance, scope, and experimental prospects of the framework, and Appendix~\ref{app:qutrit} presents the steady-state solution for the qutrit cycle.

\section{Minimal Quantum Limit-Cycle Engine and Effective Temperature}
\label{sec:model}

\begin{figure}[t]
    \centering
    \includegraphics[width=\columnwidth]{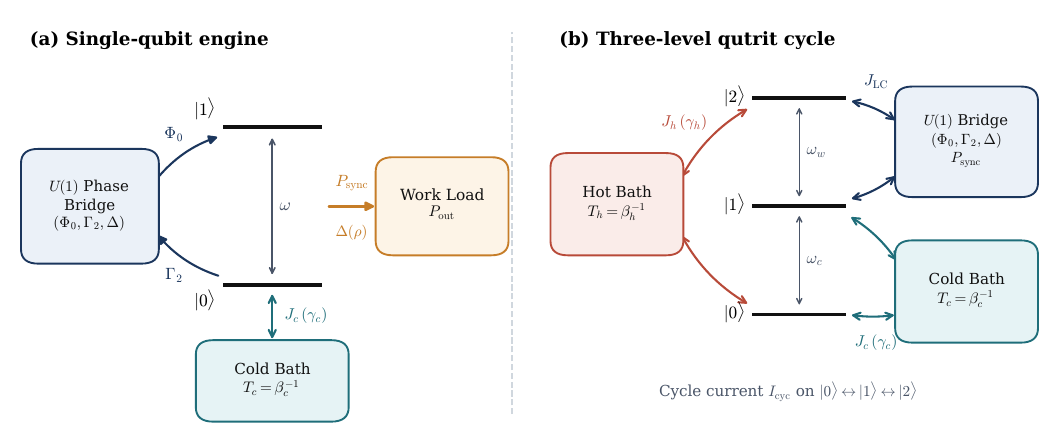}
    \caption{\textbf{Quantum limit-cycle thermal architectures.} (a) Single-qubit working medium ($H_0 = \frac{\omega}{2}\sigma_z$) coupled to the $U(1)$ phase-winding pump ($\Phi_0, \Gamma_2$) and coherent recoil $\Delta(\rho)$ (generating isentropic synchronization power $\PL$), a cold thermal bath at temperature $T_c$, and an optional external work load. (b) Three-level qutrit working medium ($H_0 = \omega_c\lvert 1\rangle\langle 1\rvert + \omega_h\lvert 2\rangle\langle 2\rvert$, $\omega_h = \omega_c + \omega_w$) in which the active $U(1)$ limit cycle operates on $\lvert 1\rangle \leftrightarrow \lvert 2\rangle$ while hot ($T_h$) and cold ($T_c$) thermal baths drive the $\lvert 0\rangle \leftrightarrow \lvert 2\rangle$ and $\lvert 0\rangle \leftrightarrow \lvert 1\rangle$ transitions, respectively.}
    \label{fig:architectures}
\end{figure}

We consider two closely related finite-dimensional architectures to show the effect of coherent pumping of the limit cycle interacting with a thermal reservoir: a minimal single-qubit limit-cycle engine with direct work extraction, and a three-level (qutrit) continuous engine or refrigerator (Fig.~\ref{fig:architectures}). Throughout this paper, we set $\hbar = k_B = 1$.

\subsection{Qubit and Qutrit Working Media Coupled to a $U(1)$ Phase Bridge}
\label{subsec:model_setup}

As our minimal autonomous oscillator, we adopt the nonlinear $U(1)$ phase-bridge dynamics of Ref.~\cite{limitcycle2026}. In the single-qubit realization, the working medium has bare Hamiltonian $H_0 = \frac{\omega}{2}\sigma_z$ with transition operators $L_- = \sigma_-$ and $L_+ = \sigma_+$. In the three-level qutrit realization, the working medium has bare Hamiltonian
\begin{equation}
    H_0 = \omega_c \lvert 1 \rangle\langle 1 \rvert + \omega_h \lvert 2 \rangle\langle 2 \rvert, \qquad \omega_h = \omega_c + \omega_w,
\end{equation}
where the active limit-cycle transition operates on the upper manifold $\lvert 1 \rangle \leftrightarrow \lvert 2 \rangle$ with frequency $\omega_w = \omega_h - \omega_c$ and ladder operators $L_- = \lvert 1 \rangle\langle 2 \rvert$ and $L_+ = \lvert 2 \rangle\langle 1 \rvert$.

In both realizations, the working medium evolves under the nonlinear master equation
\begin{equation}
    \dot{\rho} = -i\bigl[H_0 + H_{\mathrm{ent}}(t) + \Delta(\rho),\, \rho\bigr] + \mathcal{L}_{\mathrm{L}}(\rho) + \mathcal{L}_{\mathrm{th}}(\rho),
    \label{eq:master_eq}
\end{equation}
comprising three distinct physical couplings:
\begin{enumerate}
    \item \emph{$U(1)$ phase-oscillator environment.} The active transition is driven by a dissipative topological winding pump at rate $\Phi_0$ and linear decay at rate $\Gamma_2$,
    \begin{equation}
        \mathcal{L}_{\mathrm{L}}(\rho) = \Phi_0 \mathcal{D}[L_+](\rho) + \Gamma_2 \mathcal{D}[L_-](\rho),
        \label{eq:L_L}
    \end{equation}
    where $\mathcal{D}[X](\rho) := X\rho X^\dagger - \frac{1}{2}\{X^\dagger X, \rho\}$ and the pumping condition $\Phi_0 > \Gamma_2 > 0$ enforces population inversion. Phase-coherent self-oscillation is stabilized by the nonlinear coherent recoil operator
    \begin{equation}
        \Delta(\rho) = g \langle L_- \rangle L_+ + g^* \langle L_+ \rangle L_-, \qquad g = \alpha - i\beta \quad (\beta > 0),
        \label{eq:recoil}
    \end{equation}
    together with an optional weak entrainment coupling $H_{\mathrm{ent}}(t) = \lambda\bigl(Z_0(t)L_- + Z_0^*(t)L_+\bigr)$ to an external reference phase $Z_0(t) = R_E e^{i\Omega_0 t}$. For $\lambda = 0$, the dynamics is strictly autonomous and invariant under $U(1)$ phase rotations $L_\pm \to e^{\pm i\phi} L_\pm$.

    \item \emph{Cold thermal bath ($T_c = \beta_c^{-1} > 0$).} In the qutrit engine, a bosonic cold reservoir couples to the lower transition $\lvert 0 \rangle \leftrightarrow \lvert 1 \rangle$ at rate $\gamma_c$ and thermal occupancy $n_c = (e^{\beta_c \omega_c} - 1)^{-1}$. In the qubit engine, the cold bath couples directly to $\sigma_\pm$ alongside an optional work-extracting load on the limit-cycle shell.

    \item \emph{Hot thermal bath ($T_h = \beta_h^{-1} > T_c$) or direct load.} For the qutrit cycle, a hot thermal bath couples to $\lvert 0 \rangle \leftrightarrow \lvert 2 \rangle$ at rate $\gamma_h$ and occupancy $n_h = (e^{\beta_h \omega_h} - 1)^{-1}$, giving
    \begin{align}
        \mathcal{L}_{\mathrm{th}}(\rho) &= \gamma_c (n_c + 1)\mathcal{D}[\lvert 0 \rangle\langle 1 \rvert](\rho) + \gamma_c n_c \mathcal{D}[\lvert 1 \rangle\langle 0 \rvert](\rho) \nonumber \\
        &\quad + \gamma_h (n_h + 1)\mathcal{D}[\lvert 0 \rangle\langle 2 \rvert](\rho) + \gamma_h n_h \mathcal{D}[\lvert 2 \rangle\langle 0 \rvert](\rho).
        \label{eq:L_th}
    \end{align}
    Depending on the relative bias between the thermal baths and the active $U(1)$ transition, the qutrit operates as a continuous heat engine extracting work at frequency $\omega_w$ or as an autonomous refrigerator pumping heat out of the cold bath at frequency $\omega_c$ (see Appendix~\ref{app:qutrit}).
\end{enumerate}

\subsection{Effective Negative Temperature}
\label{subsec:effective_temp}

To formulate effective temperature without restricting the dynamics to two-level Bloch geometry or a fixed Hilbert-space dimension, we define the instantaneous effective inverse temperature directly from the ratio of entropy and energy rates,
\begin{equation}
    \beta_{\mathrm{eff}} := \frac{dS/dt}{dE/dt},
    \label{eq:beta_eff_rate}
\end{equation}
where $E(t) = \Tr(H_0 \rho(t))$ and $S(t) = -\Tr(\rho(t)\ln\rho(t))$ are evaluated for an arbitrary finite-dimensional state $\rho(t)$ and bare Hamiltonian $H_0$. Whenever the state evolves smoothly along a family parameterized by an order parameter or control variable, the chain rule recovers the partial derivative $\beta_{\mathrm{eff}} = \partial S/\partial E$ without invoking Bloch-sphere coordinates. Within the finite-dimensional $U(1)$-covariant phase-bridge dynamics of Eqs.~\eqref{eq:L_L}--\eqref{eq:recoil}, sustaining a nontrivial phase-coherent limit cycle strictly requires population inversion in the working medium~\cite{limitcycle2026}.

Along an active limit-cycle trajectory $\rhoL(t)$, holding the coherence amplitude fixed at its steady-state value $R_*$ while varying population inversion yields the limit-cycle inverse temperature
\begin{equation}
    \betaL := \left(\frac{dS/dt}{dE/dt}\right)_{R_*} = \left(\frac{\partial S}{\partial E}\right)_{R_*} < 0.
    \label{eq:beta_L}
\end{equation}
Evaluating the same rate ratio along the incoherent diagonal reference trajectory $\rhoinc(t)$ (where off-diagonal coherence vanishes) defines the reference inverse temperature
\begin{equation}
    \betainv := \left(\frac{dS/dt}{dE/dt}\right)_{\mathrm{inc}} = \left(\frac{\partial S}{\partial E}\right)_{\mathrm{inc}} < 0.
    \label{eq:beta_inv}
\end{equation}
In the population-inverted regime, adding energy reduces entropy at fixed coherence, so both $\betaL$ and $\betainv$ are negative; at the same time, off-diagonal coherence lowers entropy below that of the energy-matched incoherent state, $S(\rhoL) < S(\rhoinc)$. 
\paragraph*{Qubit attractor geometry}
\label{subsec:qubit}
In the single-qubit realization,
\begin{equation}
    \rhoL = \frac{1}{2}\Bigl(\mathbb{I} + z_* \sigma_z + 2R_* e^{-i\varphi(t)}\sigma_+ + 2R_* e^{i\varphi(t)}\sigma_-\Bigr),
\end{equation}
parameterized by the steady-state population inversion $z_* = \langle \sigma_z \rangle_*$ and the off-diagonal coherence amplitude $R_* = |\langle \sigma_- \rangle_*| \ge 0$. The purity radius of the attractor is
\begin{equation}
    r_* := \sqrt{z_*^2 + 4R_*^2} \in (0, 1).
    \label{eq:purity_radius}
\end{equation}
Within the finite-dimensional $U(1)$-covariant phase-bridge dynamics of Eqs.~\eqref{eq:L_L}--\eqref{eq:recoil}, sustaining a nontrivial phase-coherent limit cycle ($R_* > 0$) strictly requires population inversion, $z_* > 0$~\cite{limitcycle2026}.

The mean energy and von Neumann entropy of the limit-cycle state $\rhoL$ depend on $z_*$ and $r_*$, respectively:
\begin{align}
    E(z_*) &= \Tr(H_0 \rhoL) = \frac{\omega}{2} z_*, \label{eq:energy_qubit} \\
    S(r_*) &= -\Tr(\rhoL \ln \rhoL) = -\sum_{\pm} \frac{1 \pm r_*}{2} \ln\!\left(\frac{1 \pm r_*}{2}\right). \label{eq:S_qubit}
\end{align}
Notably, $E$ depends solely on the diagonal population $z_*$, whereas $S$ depends on both $z_*$ and $R_*$ through the purity radius $r_*$.

Defining the effective inverse temperature through the thermodynamic derivative $\beta := \partial S / \partial E$, we obtain two distinct negative inverse temperatures on the limit-cycle manifold. Holding the coherence amplitude $R_*$ fixed yields the limit-cycle inverse temperature
\begin{equation}
    \betaL := \left(\frac{\partial S}{\partial E}\right)_{R_*} = \frac{2}{\omega} \frac{dS}{dr_*} \left(\frac{\partial r_*}{\partial z_*}\right)_{R_*} = -\frac{z_*}{\omega r_*} \ln\!\left(\frac{1 + r_*}{1 - r_*}\right) < 0.
    \label{eq:beta_L}
\end{equation}
Evaluating the same derivative along the incoherent diagonal axis ($R_* = 0$, where $r_* = z_*$) yields the inversion inverse temperature of the energy-matched diagonal state $\rhoinc = \frac{1}{2}(\mathbb{I} + z_*\sigma_z)$,
\begin{equation}
    \betainv := \left.\frac{\partial S}{\partial E}\right|_{R_* = 0} = -\frac{1}{\omega} \ln\!\left(\frac{1 + z_*}{1 - z_*}\right) < 0.
    \label{eq:beta_inv}
\end{equation}
Both $\betaL$ and $\betainv$ are strictly negative whenever $z_* > 0$, reflecting the fact that adding energy to an inverted two-level system pushes the state closer to the pure excited state and therefore decreases $S$. However, whenever $R_* > 0$, we have $r_* > z_*$ and consequently $S(r_*) < S(z_*)$: the coherent limit cycle carries strictly lower entropy than an incoherent inverted state of the exact same energy.

\subsection{Apparent Efficiency ($\etaapp > 1$) in Limit-Cycle Engines}
\label{subsec:paradox}

Consider a steady-state qubit heat engine that draws a total heat current $\JQpump > 0$ from the inverted $U(1)$ pumping channel, exchanges a heat current $J_c$ with the cold thermal bath at inverse temperature $\beta_c > 0$ (with currents defined as positive into the working medium), and delivers total steady output power $\Pout > 0$. By the First Law in NESS,
\begin{equation}
    \Pout = \JQpump + J_c.
    \label{eq:first_law_naive}
\end{equation}
If one treats the limit-cycle oscillator simply as an effective thermal reservoir at inverse temperature $\betaL < 0$ and ignores both off-diagonal coherence ($R_* > 0$) and the internal dissipation of the $U(1)$ pump, a naive two-reservoir Clausius inequality would read
\begin{equation}
    -\betaL \JQpump - \beta_c J_c \ge 0.
    \label{eq:clausius_naive}
\end{equation}
Eliminating $J_c = \Pout - \JQpump$ via Eq.~\eqref{eq:first_law_naive} yields an apparent thermal efficiency $\etaapp := \Pout / \JQpump$ bounded by
\begin{equation}
    \etaapp = \frac{\Pout}{\JQpump} \le 1 - \frac{\betaL}{\beta_c} = 1 + \frac{|\betaL|}{\beta_c} > 1.
    \label{eq:eta_app_bound}
\end{equation}

Whenever the machine operates in the regime $1 < \etaapp \le 1 + |\betaL|/\beta_c$, Eq.~\eqref{eq:first_law_naive} implies $J_c = \Pout - \JQpump > 0$: the engine converts $100\%$ of the energy supplied by the pump \emph{plus} heat absorbed from the positive-temperature cold bath into work. While efficiencies exceeding unity are permitted by the First Law for negative-temperature reservoirs~\cite{negtemp_prxq}, applying Eq.~\eqref{eq:clausius_naive} to a quantum limit cycle misses two essential features: (i) the off-diagonal coherence $R_* > 0$ stores an operational free-energy surplus that supports direct, isentropic work extraction, and (ii) sustaining $z_* > 0$ and $R_* > 0$ incurs an irreducible housekeeping entropy cost inside the $U(1)$ winding channel. Formulating a synchronization measure directly from the Helmholtz free energy brings both features into a single thermodynamic framework.

\section{Coherent Free Energy as an Operational Synchronization Measure}
\label{sec:measure}

In this section, we establish our central result in arbitrary finite dimension: the coherent portion of the standard Helmholtz free energy on the limit-cycle manifold satisfies all structural and operational criteria of a bona fide quantum synchronization measure, without requiring variational minimization, basis-dependent dephasing maps, or restriction to two-level Bloch coordinates.

\subsection{Definition and Formal Measure Properties}
\label{subsec:measure_props}

Consider a finite-dimensional limit-cycle attractor $\rhoL(t)$ governed by Eqs.~\eqref{eq:L_L}--\eqref{eq:recoil}, characterized by its mean energy $E = \Tr(H_0 \rhoL)$ and non-vanishing off-diagonal synchronization order parameter $R_* := |\langle L_- \rangle_*| \ge 0$ on the active $U(1)$ transition. Let $\rhoinc$ denote the energy-matched incoherent reference state on the diagonal manifold ($R_* = 0$) satisfying $E(\rhoinc) = E(\rhoL)$. Within finite-dimensional $U(1)$-covariant phase-bridge dynamics, sustaining $R_* > 0$ requires population inversion on the active transition~\cite{limitcycle2026}, placing $\rhoinc$ on the descending branch of the entropy-energy curve where its rate-ratio inverse temperature $\betainv = [(dS/dt)/(dE/dt)]_{\mathrm{inc}}$ [Eq.~\eqref{eq:beta_inv}] is strictly negative, $\Tinv := \betainv^{-1} < 0$.

Evaluating the standard Helmholtz free energy at the reference temperature $\Tinv$ of the energy-matched incoherent state,
\begin{equation}
    F(\rho) := E(\rho) - \Tinv S(\rho),
    \label{eq:helmholtz_def}
\end{equation}
we define the coherent free-energy surplus as the difference between the incoherent reference and the synchronized limit-cycle state:
\begin{align}
    \dWL(\rhoL) &:= F(\rhoinc) - F(\rhoL) \nonumber \\
    &= -\Tinv\Bigl[S(\rhoinc) - S(\rhoL)\Bigr] \nonumber \\
    &= |\Tinv|\Bigl[S(\rhoinc) - S(\rhoL)\Bigr].
    \label{eq:dW_L_def}
\end{align}
Because $E(\rhoL) = E(\rhoinc)$, the internal energy terms cancel identically, leaving a purely entropic work potential weighted by $|\Tinv| > 0$. Note that $\Tinv$ is defined specifically on the energy-matched incoherent reference $\rhoinc$, and $F(\rho)$ is evaluated at that reference temperature; this makes $\dWL$ well-defined on the limit-cycle manifold in any finite dimension without presupposing a globally fixed-temperature Helmholtz state function across arbitrary states.

Equation~\eqref{eq:dW_L_def} satisfies four foundational properties that qualify $\dWL$ as an operational measure of quantum synchronization:

\begin{enumerate}
    \item \emph{Faithfulness.} Among all states sharing a fixed mean energy $E$ on the active limit-cycle manifold, the diagonal reference state $\rhoinc$ maximizes the von Neumann entropy $S$, with strict inequality $S(\rhoL) < S(\rhoinc)$ whenever off-diagonal coherence $R_* = |\langle L_- \rangle_*| > 0$ is present (by strict concavity of $S(\rho) = -\Tr(\rho\ln\rho)$ under pinching/dephasing of off-diagonal elements). Since $|\Tinv| > 0$, we have
    \begin{equation}
        \dWL(\rhoL) \ge 0, \qquad \dWL(\rhoL) = 0 \iff R_* = 0.
        \label{eq:faithfulness}
    \end{equation}
    Thus $\dWL$ vanishes if and only if the system sits in an unsynchronized diagonal state and is strictly positive throughout the phase-coherent limit-cycle regime.

    \item \emph{$U(1)$ phase invariance.} Because both $S(\rhoL)$ and $S(\rhoinc)$ are invariant under $U(1)$ phase rotations generated by $H_0$, $\dWL$ is strictly invariant under $\rhoL \mapsto e^{-i\phi H_0/\omega_w}\rhoL e^{i\phi H_0/\omega_w}$ and remains constant along the autonomous limit-cycle orbit $\varphi(t) = \Omega_* t + \varphi_0$.

    \item \emph{Strict monotonicity in synchronization amplitude.} Along the family of limit-cycle states at fixed mean energy $E$ (where $\rhoinc$ and $|\Tinv|$ are held fixed), increasing the coherence amplitude $R_*$ strictly increases the spectral spread of $\rhoL$ via Schur concavity of $S(\rho)$, lowering $S(\rhoL)$ monotonically:
    \begin{equation}
        \left(\frac{\partial \dWL}{\partial R_*}\right)_{E} = -|\Tinv| \left(\frac{\partial S(\rhoL)}{\partial R_*}\right)_{E} > 0,
        \label{eq:monotonicity}
    \end{equation}
    for all $R_* > 0$. In the single-qubit realization ($E = \frac{\omega}{2}z_*$, $r_* = \sqrt{z_*^2 + 4R_*^2}$), Eq.~\eqref{eq:monotonicity} evaluates explicitly to
    \begin{equation}
        \left(\frac{\partial \dWL}{\partial R_*}\right)_{E} = \frac{2|\Tinv| R_*}{r_*} \ln\!\left(\frac{1 + r_*}{1 - r_*}\right) = \frac{2\omega R_*}{z_*} \frac{|\betaL|}{|\betainv|} > 0,
        \label{eq:monotonicity_thermo}
    \end{equation}
    confirming that $\dWL$ increases strictly and smoothly with the synchronization order parameter $R_*$.

    \item \emph{No variational minimization and direct operational meaning.} Geometric measures of quantum synchronization~\cite{geom_sync_prr} define synchronization via the minimized relative entropy $S_{\mathrm{sync}}(\rho) = \min_{\sigma \in \mathcal{M}_{\mathrm{L}}} S(\rho \Vert \sigma)$ over a reference manifold $\mathcal{M}_{\mathrm{L}}$ of limit-cycle states, requiring numerical or analytical optimization and auxiliary dephasing maps to connect to thermodynamics. By contrast, $\dWL$ is computed directly from the unminimized entropy $S$ of $\rhoL$ and its energy-matched diagonal state $\rhoinc$. Operationally, $\dWL$ is the exact free-energy surplus---and hence the extra work potential---stored in off-diagonal phase coherence relative to an incoherent inverted state of identical energy~\cite{negtemp_prxq}.
\end{enumerate}

\subsection{Differential Thermodynamic Identity and Synchronization Work}
\label{subsec:diff_identity}

The operational role of $\dWL$ follows directly from the rate-ratio definition of inverse temperature on the limit-cycle manifold. Parameterizing smooth variations along the limit-cycle manifold by the mean energy $E$ and coherence amplitude $R_*$, the chain rule for $S(E, R_*)$ reads
\begin{equation}
    \frac{dS}{dt} = \left(\frac{\partial S}{\partial E}\right)_{R_*} \frac{dE}{dt} + \left(\frac{\partial S}{\partial R_*}\right)_{E} \frac{dR_*}{dt}.
    \label{eq:chain_rule_rates}
\end{equation}
Identifying the limit-cycle inverse temperature $\betaL = [(dS/dt)/(dE/dt)]_{R_*} = (\partial S/\partial E)_{R_*} < 0$ from Eq.~\eqref{eq:beta_L} and multiplying through by $\TL := \betaL^{-1} < 0$ yields the exact differential thermodynamic identity in arbitrary finite dimension:
\begin{align}
    dE &= \TL\,dS - \muL\,dR_*, \nonumber \\
    \muL &:= -\left(\frac{\partial E}{\partial R_*}\right)_{S} = \TL \left(\frac{\partial S}{\partial R_*}\right)_{E} > 0,
    \label{eq:diff_identity}
\end{align}
where the positivity of $\muL$ follows because both $\TL < 0$ and $(\partial S/\partial R_*)_E < 0$. Here $R_*$ acts as a work-conjugate collective coordinate and $\muL > 0$ is the \emph{limit-cycle chemical potential}. Comparing Eq.~\eqref{eq:diff_identity} with Eq.~\eqref{eq:monotonicity} links the susceptibility of our synchronization measure directly to $\muL$ and the ratio of rate-derived inverse temperatures:
\begin{equation}
    \left(\frac{\partial \dWL}{\partial R_*}\right)_{E} = \muL \frac{|\betaL|}{|\betainv|}.
    \label{eq:dW_muL_link}
\end{equation}
In the single-qubit case, Eq.~\eqref{eq:diff_identity} reduces to $\muL = 2\omega R_* / z_* > 0$.

In the non-equilibrium steady state governed by Eq.~\eqref{eq:master_eq}, we define the dissipative pump heat current supplied by the $U(1)$ winding channel and the coherent synchronization power extracted by the recoil operator $\Delta(\rho)$ directly from the generator for any finite-dimensional working medium:
\begin{align}
    \JQpump &:= \Tr\bigl(H_0 \mathcal{L}_{\mathrm{L}}[\rhoL]\bigr), \nonumber \\
    \PL  &:= i\Tr\bigl([H_0, \Delta(\rhoL)]\rhoL\bigr) = 2\omega_w \beta R_*^2 \ge 0,
    \label{eq:currents_def}
\end{align}
where $\omega_w$ is the transition frequency of the active $U(1)$ manifold ($[H_0, L_\pm] = \pm\omega_w L_\pm$, with $\omega_w = \omega$ for a qubit). The net residual energy current delivered by the combined $U(1)$ interface ($\mathcal{L}_{\mathrm{L}} + \Delta$) to the thermal bath and any external work load is therefore
\begin{equation}
    \JL := \JQpump - \PL.
    \label{eq:energy_split}
\end{equation}
Because $\Delta(\rho)$ generates unitary rotation in the instantaneous state space, $\PL$ carries zero entropy flux ($dS = 0$) and vanishes if and only if $\dWL = 0$.

\subsection{Scaling Across the Hopf Bifurcation and Entrainment Response}
\label{subsec:scaling}

\begin{figure}[t]
    \centering
    \includegraphics[width=\columnwidth]{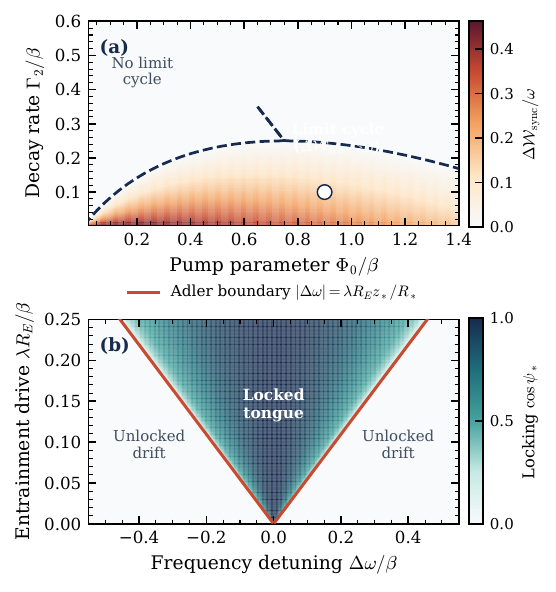}
    \caption{\textbf{Synchronization free-energy landscape and Arnold entrainment tongue.} (a) Dimensionless coherent free-energy surplus $\dWL/\omega$ for the single-qubit realization in the $(\Phi_0/\beta, \Gamma_2/\beta)$ plane, bounded by the Hopf bifurcation threshold (dashed curve); the circle $(\circ)$ marks the operating point $(\Phi_0/\beta, \Gamma_2/\beta) = (0.9, 0.1)$. (b) Heatmap of the Adler phase-locking tongue in the $(\Delta\omega/\beta, \lambda R_E/\beta)$ plane at the marked operating point, bounded by $|\Delta\omega| = \lambda R_E z_*/R_*$.}
    \label{fig:hopf_arnold}
\end{figure}

\begin{figure}[t]
    \centering
    \includegraphics[width=\columnwidth]{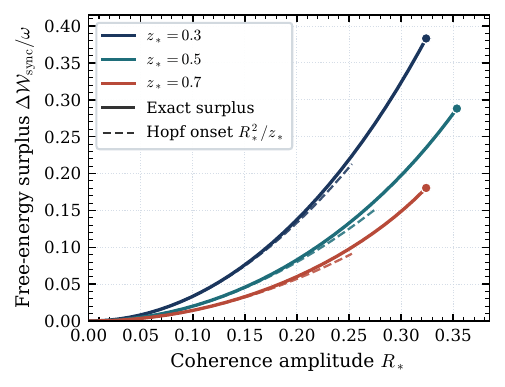}
    \caption{\textbf{Coherent Helmholtz free-energy surplus $\dWL$ as a synchronization measure.} Solid curves show $\dWL / \omega$ versus the coherence amplitude $R_*$ in the single-qubit realization at fixed population inversions $z_* = 0.3, 0.5, 0.7$, illustrating faithfulness ($\dWL = 0 \iff R_* = 0$) and strict monotonicity up to the physical boundary $R_*^{\max} = \sqrt{z_*(1 - z_*)/2}$ (filled circles). Dashed curves show the near-threshold quadratic law $\dWL / \omega \simeq R_*^2 / z_*$ [Eq.~\eqref{eq:hopf_scaling}] governing the onset across the supercritical Hopf bifurcation.}
    \label{fig:dW_scaling}
\end{figure}

Beyond its formal properties, $\dWL$ behaves as a physical order parameter across the autonomous synchronization transition in arbitrary finite dimension (Fig.~\ref{fig:dW_scaling}). Near the supercritical Hopf bifurcation threshold ($R_* \to 0^+$), perturbing the diagonal reference state $\rhoinc$ by a small $U(1)$ off-diagonal coherence $\delta\rho = R_*(e^{-i\varphi}L_+ + e^{i\varphi}L_-)$ gives the second-order expansion of the von Neumann entropy around $\rhoinc$ (noting that $\Tr(\delta\rho \ln\rhoinc) = 0$ because $\rhoinc$ is diagonal in the energy basis):
\begin{equation}
    S(\rhoinc) - S(\rhoL) = c_2\,|\betainv|\,R_*^2 + \mathcal{O}(R_*^4),
\end{equation}
where $c_2 > 0$ is a positive spectral weight determined by the diagonal populations of $\rhoinc$ on the active transition (for a qubit with inversion $z_*$, $c_2 = \omega/z_*$). Multiplying by $|\Tinv| = |\betainv|^{-1}$, the inverse-temperature factor cancels identically, yielding the universal quadratic near-threshold scaling
\begin{equation}
    \dWL = c_2 R_*^2 + \mathcal{O}(R_*^4) = \frac{1}{2}\muL R_* + \mathcal{O}(R_*^4),
    \label{eq:hopf_scaling}
\end{equation}
where the second equality follows from $\muL = 2c_2 R_* + \mathcal{O}(R_*^3)$ via Eq.~\eqref{eq:dW_muL_link}. Because the squared coherence amplitude grows linearly with distance above the Hopf threshold, $R_*^2 \propto (\Phi_0 - \Phi_0^{\mathrm{th}})$~\cite{limitcycle2026}, $\dWL$ exhibits a sharp onset: $\dWL = 0$ below threshold and $\dWL \propto (\Phi_0 - \Phi_0^{\mathrm{th}})$ immediately above threshold, mirroring the onset of the coherent power $\PL = 2\omega_w\beta R_*^2$ (Fig.~\ref{fig:hopf_arnold}).

Similarly, when a weak resonant entrainment signal $H_{\mathrm{ent}}(t) = \lambda(Z_0(t)L_- + Z_0^*(t)L_+)$ ($\lambda > 0$) locks the oscillator phase inside the Arnold tongue, the steady-state coherence amplitude shifts by $\delta R_*(\lambda)$ and Eq.~\eqref{eq:dW_muL_link} translates this phase-locking enhancement directly into a free-energy gain $\delta\dWL(\lambda) \simeq \muL (|\betaL|/|\betainv|)\,\delta R_*(\lambda)$ for any finite-dimensional working medium. Conversely, as $R_*$ increases at fixed mean energy $E$, $\dWL$ grows monotonically toward $|\Tinv|S(\rhoinc)$, subject to the dissipation bound established in Section~\ref{sec:thermo_apps}.

\section{Thermodynamic Consequences: Entropy, entropic Bookkeeping, and Qutrit Cycles}
\label{sec:thermo_apps}

Because the synchronization measure $\dWL = F(\rhoinc) - F(\rhoL)$ is constructed directly from standard thermodynamic state functions, a nonzero value ($\dWL > 0$) carries immediate operational consequences for dissipation bounds and energy conversion in autonomous thermal machines.

\subsection{Clock Entropy and Coherence-Dissipation Bound}
\label{subsec:housekeeping}

Sustaining a nonzero synchronization surplus $\dWL > 0$ in a finite-dimensional working medium requires continuously driving the dissipative $U(1)$ phase-winding channel $\mathcal{L}_{\mathrm{L}}$ in Eq.~\eqref{eq:L_L} with $\Phi_0 > \Gamma_2 > 0$. We first analyze the two-channel single-qubit engine coupled to $\mathcal{L}_{\mathrm{L}}$ and the cold bath $\mathcal{L}_c$. Assigning the pump inverse temperature
\begin{equation}
    \beta_p := \frac{1}{\omega}\ln\!\left(\frac{\Gamma_2}{\Phi_0}\right) < \betainv < 0
    \label{eq:beta_p_app}
\end{equation}
to the winding channel, the stationary state of $\mathcal{L}_{\mathrm{L}}$ alone is the inverted Gibbs state $\rho_p = e^{-\beta_p H_0}/Z_p$, while the cold thermal bath $\mathcal{L}_c$ relaxes toward $\rho_c = e^{-\beta_c H_0}/Z_c$. Because the coherent commutator $-i[H_0 + \Delta(\rhoL), \rhoL]$ is unitary and $\dot{S}(\rhoL) = 0$ in NESS, Spohn's inequality~\cite{spohn1978} applied to $\mathcal{L}_{\mathrm{L}}$ and $\mathcal{L}_c$ yields the exact total entropy production rate
\begin{equation}
    \Sigmadot = -\beta_p \JQpump - \beta_c J_c \ge 0,
    \label{eq:spohn_total}
\end{equation}
where $J_c := \Tr(H_0 \mathcal{L}_c[\rhoL])$. Adding and subtracting $\betainv \JQpump$ in Eq.~\eqref{eq:spohn_total} yields the exact algebraic identity
\begin{equation}
    \Sigmadot = \underbrace{\bigl(-\betainv \JQpump - \beta_c J_c\bigr)}_{\Sigmaex} + \underbrace{(\betainv - \beta_p)\JQpump}_{\Sigmaclock} \ge 0,
    \label{eq:second_law_split_app}
\end{equation}
which separates $\Sigmadot$ into an excess thermal-engine contribution $\Sigmaex$ referenced to the energy-matched inversion temperature $\betainv$ and an irreducible housekeeping clock entropy $\Sigmaclock$ required to sustain the population-inverting $U(1)$ pump.

In general, the Second Law constrains only the sum $\Sigmaex + \Sigmaclock \ge 0$. In the autonomous qubit regime without an external reverse-driving load, however, steady-state energy balance $\JL + J_c = 0$ [with Eq.~\eqref{eq:energy_split}] gives $\JQpump = \PL - J_c$, while $J_c = -\frac{\omega}{2}\gamma_c[(2n_c+1)z_* + 1] < 0$ because the cold bath absorbs heat from the inverted qubit ($z_* > 0$). Substituting $\JQpump = \PL - J_c$ into $\Sigmaex$ gives
\begin{equation}
    \Sigmaex = |\betainv|\PL + \bigl(\beta_c + |\betainv|\bigr)|J_c| > 0,
    \label{eq:sigma_ex_positive}
\end{equation}
confirming that both $\Sigmaex$ and $\Sigmaclock = (|\beta_p| - |\betainv|)\JQpump$ are strictly positive throughout autonomous limit-cycle operation. Crucially, $\Sigmaclock$ persists even when the thermal-bath coupling vanishes ($\gamma_c \to 0$, where $\JQpump = \PL > 0$ and $\Sigmaex \to |\betainv|\PL$), thus quantifying the irreducible thermodynamic cost of self-sustained oscillation.

\begin{figure}[t]
    \centering
    \includegraphics[width=\columnwidth]{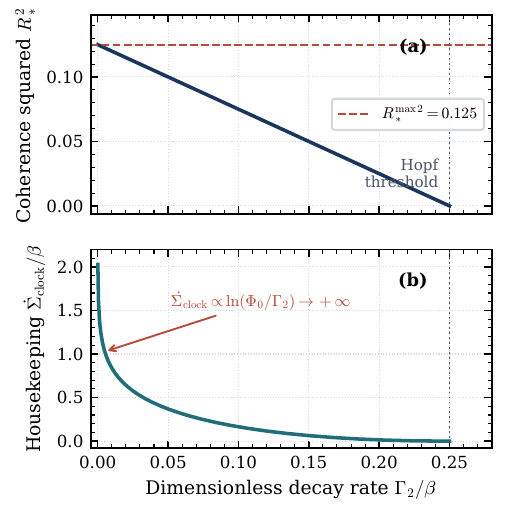}
    \caption{\textbf{Coherence-dissipation trade-off and housekeeping clock entropy.} (a) Steady-state coherence squared $R_*^2$ versus linear decay rate $\Gamma_2$ at fixed inversion $z_* = 0.5$ ($\gamma_c = 0$, $\Phi_0 = 2\beta z_*$), approaching the maximum-coherence boundary $R_*^{\max\,2} = z_*(1 - z_*)/2 = 0.125$ [Eq.~\eqref{eq:R_max_bound}] as $\Gamma_2 \to 0$. (b) Corresponding housekeeping clock entropy production $\Sigmaclock$ [Eq.~\eqref{eq:third_law_divergence}], illustrating the logarithmic divergence $\Sigmaclock \propto \ln(\Phi_0/\Gamma_2) \to +\infty$ as the maximum-coherence boundary is approached.}
    \label{fig:housekeeping}
\end{figure}

Equation~\eqref{eq:second_law_split_app} also imposes a \emph{non-equilibrium  constraint} for the present limit-cycle architecture. Defining the combined upward and downward transition rates $\Gamma_+ := \Phi_0 + \gamma_c n_c$ and $\Gamma_- := \Gamma_2 + \gamma_c(n_c + 1)$, the steady-state qubit attractor satisfies $z_* = (\Gamma_+ + \Gamma_-)/(2\beta)$ and $4\beta R_*^2 = (\Gamma_+ - \Gamma_-) - (\Gamma_+ + \Gamma_-)z_*$~\cite{limitcycle2026}. Eliminating $\Gamma_+ + \Gamma_-$ yields the exact coherence-dissipation relation
\begin{equation}
    R_*^2 = \frac{z_*(1 - z_*)}{2} - \frac{\Gamma_-}{2\beta} \le \frac{z_*(1 - z_*)}{2},
    \label{eq:R_max_bound}
\end{equation}
with equality if and only if $\Gamma_- \to 0$ (which requires both $\gamma_c \to 0$ and $\Gamma_2 \to 0$). Consequently, the purity radius satisfies $r_*^2 = z_*^2 + 4R_*^2 \le 2z_* - z_*^2 < 1$ for all $z_* \in (0, 1)$: approaching a pure state ($r_* \to 1$) kinematically forces $z_* \to 1$ and $R_* \to 0$, collapsing the limit cycle onto the pure excited state with $\JQpump = \PL \to 0$. Conversely, at any \emph{fixed} inversion $z_* \in (0, 1)$, saturating the maximum-coherence boundary $R_*^2 \to \frac{1}{2}z_*(1 - z_*)$---and thereby maximizing $\dWL$ at fixed energy---requires taking $\gamma_c \to 0$ and $\Gamma_2 \to 0$ at fixed $\Phi_0 = 2\beta z_* > 0$. Along this limit, the pump heat current approaches the strictly positive value $\JQpump \to \omega\beta z_*(1 - z_*) > 0$ while $\beta_p = \frac{1}{\omega}\ln(\Gamma_2/\Phi_0) \to -\infty$, causing the housekeeping clock entropy to diverge (Fig.~\ref{fig:housekeeping}):
\begin{equation}
    \Sigmaclock = \bigl(|\beta_p| - |\betainv|\bigr)\JQpump \xrightarrow{\Gamma_2 \to 0} +\infty.
    \label{eq:third_law_divergence}
\end{equation}
Thus, reaching the maximum-coherence boundary $R_*^2 = \frac{1}{2}z_*(1 - z_*)$ at fixed inversion requires infinite housekeeping entropy production.

\subsection{Entropy Bookkeeping and Qutrit Cycle Bounds}
\label{subsec:paradox_resolution}

We now connect the free-energy and entropy bookkeeping to the performance bounds of both the qubit engine and the three-level qutrit machine.

For the two-channel qubit engine of Eqs.~\eqref{eq:spohn_total}--\eqref{eq:second_law_split_app}, when an external load extracts additional steady power $P_{\mathrm{load}} = \JL + J_c$, the total output power is $\Pout := \PL + P_{\mathrm{load}} = \JQpump + J_c$. Whenever the machine absorbs heat from the cold bath ($J_c > 0$), the apparent thermal efficiency $\etaapp := \Pout / \JQpump = 1 + J_c / \JQpump$ exceeds unity, consistent with the First Law and the negative effective temperature of the inverted winding pump~\cite{negtemp_prxq}. Eliminating $J_c = \Pout - \JQpump$ directly from the total Second-Law inequality $\Sigmadot = -\beta_p \JQpump - \beta_c J_c \ge 0$ in Eq.~\eqref{eq:spohn_total} yields the exact reversible power bound
\begin{multline}
    \Pout \le \Prev := \left(1 + \frac{|\beta_p|}{\beta_c}\right)\JQpump \\ = \left(1 + \frac{|\betainv|}{\beta_c}\right)\JQpump + \frac{\Sigmaclock}{\beta_c},
    \label{eq:Pout_max_app}
\end{multline}
where the second equality follows from the identity~\eqref{eq:second_law_split_app}.

Defining the Second-Law efficiency as the ratio of extracted power to this reversible thermodynamic bound gives
\begin{equation}
    \etaII := \frac{\Pout}{\Prev} = 1 - \frac{\Sigmadot}{\beta_c \Prev} \le 1.
    \label{eq:eta_II_app}
\end{equation}
Equations~\eqref{eq:Pout_max_app} and~\eqref{eq:eta_II_app} provide a transparent entropic bookkeeping for the qubit engine: $\etaapp > 1$ reflects the negative-temperature Carnot boost of the inverted pump alongside the isentropic extraction of $\PL$, while $1 - \etaII$ directly measures the total entropy production $\Sigmadot = \Sigmaex + \Sigmaclock$ in units of $\beta_c \Prev$.

In the three-level qutrit architecture ($\omega_h = \omega_c + \omega_w$) coupled to both hot and cold thermal reservoirs ($T_h > T_c > 0$), the total entropy balance must account for all three dissipative environments:
\begin{equation}
    \Sigmadot_{\mathrm{qutrit}} = -\beta_p \JQpump - \beta_c J_c - \beta_h J_h \ge 0,
    \label{eq:spohn_qutrit}
\end{equation}
where $$\JQpump := \Tr(H_0 \mathcal{L}_{\mathrm{L}}[\rhoL]),$$  and $J_c := \Tr(H_0 \mathcal{L}_c[\rhoL])$, and $J_h := \Tr(H_0 \mathcal{L}_h[\rhoL])$ are all defined consistently as positive into the working medium, and $\beta_p := \omega_w^{-1}\ln(\Gamma_2/\Phi_0) < 0$.

Using the steady-state qutrit cycle current $I_{\mathrm{cyc}}$ derived in Appendix~\ref{app:qutrit}, the bath heat currents satisfy $J_c = \omega_c I_{\mathrm{cyc}}$ and $J_h = -\omega_h I_{\mathrm{cyc}}$, while the residual energy current supplied by the active $\lvert 1 \rangle \leftrightarrow \lvert 2 \rangle$ transition to the thermal cycle is $\JL = \JQpump - \PL = \omega_w I_{\mathrm{cyc}} = -(J_c + J_h)$. Substituting these relations into Eq.~\eqref{eq:spohn_qutrit} and splitting $-\beta_p \JQpump = -\beta_{\mathrm{inv},w}\JQpump + \Sigmaclock$ (where $\beta_{\mathrm{inv},w} := -\omega_w^{-1}\ln(p_2/p_1) < 0$ on the active transition) shows that $\Sigmaclock > 0$ strictly enforces the quantum-level thermal bounds
\begin{equation}
    \mathrm{COP} = \frac{\omega_c}{\omega_w} < \mathrm{COP}_{\mathrm{Carnot}}, \qquad \eta = \frac{\omega_w}{\omega_h} < \eta_{\mathrm{Carnot}},
    \label{eq:qutrit_bounds_app}
\end{equation}
for refrigerator ($I_{\mathrm{cyc}} > 0$, work input $\JL = \omega_w I_{\mathrm{cyc}} > 0$) and heat-engine ($I_{\mathrm{cyc}} < 0$, work output $-\JL = \omega_w |I_{\mathrm{cyc}}| > 0$) operation, respectively.

\section{Discussion}
\label{sec:discussion}

Measuring synchronization through the coherent Helmholtz free-energy surplus $\dWL = F(\rhoinc) - F(\rhoL)$ shifts the emphasis from state-space geometry to physical energetics. In finite-dimensional oscillators, phase-space distributions become diffuse and geometric distances based on minimized relative entropy require optimization over reference manifolds \cite{geom_sync_prr}. By comparing the synchronized state directly against an energy-matched diagonal state at its reference temperature $\Tinv$, $\dWL$ gives a straightforward measure that tracks coherence at fixed energy without variational minimization or auxiliary dephasing maps.

Because this measure is built from standard energy and entropy bookkeeping, it ties synchronization directly to the thermodynamics of autonomous thermal machines. The differential relation $dE = \TL\,dS - \muL\,dR_*$ gives $R_*$ a clear thermodynamic role through the limit-cycle chemical potential $\muL$, while separating the coherent recoil power $\PL$ from the dissipative pump heat $\JQpump$ clarifies how apparent efficiencies above unity arise when heat is drawn from a cold bath \cite{negtemp_prxq}. At the same time, splitting entropy production into excess and housekeeping clock contributions shows that coherent self-oscillation carries an ongoing dissipation cost even without external thermal loads, and that approaching the maximum-coherence boundary at fixed inversion drives this housekeeping cost upward without bound.

Within the $U(1)$-covariant phase-bridge framework of Ref.~\cite{limitcycle2026}, sustaining a coherent limit cycle in a finite-dimensional system goes hand in hand with population inversion and a negative reference temperature, making $\dWL > 0$ natural for this class of dynamics. Extending these ideas to multi-level qudits, coupled oscillator networks, and broader non-equilibrium driving protocols is a natural next step.

In the laboratory, $\dWL$ is directly accessible from the steady-state inversion and coherence amplitude of the active transition, which can be reconstructed through standard state tomography without full process reconstruction. Trapped-ion platforms with internal electronic or hyperfine levels and laser cooling or optical pumping \cite{rossnagel2016,vonlindenfels2019}, as well as superconducting transmon qutrits coupled to microwave resonators and parametric amplifiers \cite{pekola2015,senior2020}, offer natural settings to observe the onset of $\dWL$ across the Hopf bifurcation and test the interplay between coherent work extraction and housekeeping dissipation.

\section{Conclusion}
\label{sec:conclusion}

We have shown that the coherent portion of the Helmholtz free energy---defined as the free-energy surplus $\dWL = F(\rhoinc) - F(\rhoL)$ of a coherent limit cycle over its energy-matched incoherent state at the latter's effective temperature - serves as a direct, operational measure of quantum synchronization for finite-dimensional phase-bridge limit cycles. The surplus is faithful, invariant under $U(1)$ phase rotations, strictly increasing with coherence amplitude at fixed mean energy, and quadratic in its onset near the Hopf bifurcation, all without requiring variational optimization over reference manifolds.

Equally important, grounding synchronization in a standard thermodynamic potential connects it naturally to the First and Second Laws in autonomous thermal machines. Through the differential thermodynamic identity, the separation of synchronization work from pump heat, the housekeeping clock entropy and coherence-dissipation bound, and the entropic bookkeeping for qubit and qutrit cycles, $\dWL$ provides a unified way to relate coherence, work potential, and dissipation in finite-dimensional quantum limit cycles.

Looking ahead, treating synchronization as an active thermodynamic resource opens promising directions for noisy intermediate-scale quantum (NISQ) devices and quantum thermal machines, such as stabilizing coherent timing or work extraction in small engineered registers. A particularly natural extension is examining how limit-cycle coherence and its housekeeping cost shape output power fluctuations and precision bounds, including thermodynamic uncertainty relations (TURs); we provide a brief non-perturbative discussion of how our framework bears on TUR bounds in the Supplemental Material.

\appendix

\section{Qutrit Steady-State Populations and Cycle Current}
\label{app:qutrit}

In this appendix, we derive the exact non-equilibrium steady-state (NESS) populations, coherence amplitude, and cycle current $I_{\mathrm{cyc}}$ for the three-level qutrit limit-cycle engine introduced in Section~\ref{subsec:model_setup}.

Let $p_k := \langle k \rvert \rho \lvert k \rangle$ ($k \in \{0, 1, 2\}$) denote the diagonal level populations satisfying $p_0 + p_1 + p_2 = 1$, and let $\rho_{21} = \langle L_- \rangle = R e^{-i\varphi(t)}$ denote the off-diagonal coherence on the active transition $\lvert 1 \rangle \leftrightarrow \lvert 2 \rangle$ with amplitude $R \ge 0$. Defining the shorthand thermal transition rates
\begin{align}
    \gamma_c^- &:= \gamma_c (n_c + 1), & \gamma_c^+ &:= \gamma_c n_c, \\
    \gamma_h^- &:= \gamma_h (n_h + 1), & \gamma_h^+ &:= \gamma_h n_h,
\end{align}
and evaluating the master equation~\eqref{eq:master_eq} in the energy eigenbasis (at $\lambda = 0$) yields the closed Bloch equations for the qutrit:
\begin{align}
    \dot{p}_0 &= \gamma_c^- p_1 - \gamma_c^+ p_0 + \gamma_h^- p_2 - \gamma_h^+ p_0, \label{eq:qutrit_p0} \\
    \dot{p}_1 &= \gamma_c^+ p_0 - \gamma_c^- p_1 + \Gamma_2 p_2 - \Phi_0 p_1 + 2\beta R^2, \label{eq:qutrit_p1} \\
    \dot{p}_2 &= \gamma_h^+ p_0 - \gamma_h^- p_2 + \Phi_0 p_1 - \Gamma_2 p_2 - 2\beta R^2, \label{eq:qutrit_p2} \\
    \dot{R} &= \bigl[\beta (p_2 - p_1) - \gamma_\perp\bigr] R, \label{eq:qutrit_R}
\end{align}
where the total transverse dephasing rate on the active transition is
\begin{equation}
    \gamma_\perp := \frac{1}{2}\bigl(\Phi_0 + \Gamma_2 + \gamma_c^- + \gamma_h^-\bigr).
\end{equation}
The terms $\pm 2\beta R^2$ in Eqs.~\eqref{eq:qutrit_p1}--\eqref{eq:qutrit_p2} arise directly from the coherent recoil commutator $-i[\Delta(\rho), \rho]$ with $g = \alpha - i\beta$ ($\beta > 0$) and correspond to the isentropic synchronization power $\PL = 2\omega_w \beta R^2$ extracted on the $\lvert 1 \rangle \leftrightarrow \lvert 2 \rangle$ transition.

In the phase-coherent limit-cycle regime ($R_* > 0$), setting $\dot{R} = 0$ in Eq.~\eqref{eq:qutrit_R} pins the steady-state population inversion on the active transition to
\begin{equation}
    p_2 - p_1 = \frac{\gamma_\perp}{\beta} > 0.
    \label{eq:qutrit_inversion}
\end{equation}
Combining Eq.~\eqref{eq:qutrit_inversion} with normalization $p_0 + p_1 + p_2 = 1$ and the steady-state condition $\dot{p}_0 = 0$ from Eq.~\eqref{eq:qutrit_p0} gives a linear system for the three populations, with exact solution
\begin{align}
    p_0 &= \frac{\gamma_c^- + \gamma_h^- + (\gamma_h^- - \gamma_c^-)\frac{\gamma_\perp}{\beta}}{2(\gamma_c^+ + \gamma_h^+) + \gamma_c^- + \gamma_h^-}, \label{eq:p0_sol} \\
    p_1 &= \frac{\gamma_c^+ + \gamma_h^+ - (\gamma_c^+ + \gamma_h^+ + \gamma_h^-)\frac{\gamma_\perp}{\beta}}{2(\gamma_c^+ + \gamma_h^+) + \gamma_c^- + \gamma_h^-}, \label{eq:p1_sol} \\
    p_2 &= \frac{\gamma_c^+ + \gamma_h^+ + (\gamma_c^+ + \gamma_h^+ + \gamma_c^-)\frac{\gamma_\perp}{\beta}}{2(\gamma_c^+ + \gamma_h^+) + \gamma_c^- + \gamma_h^-}. \label{eq:p2_sol}
\end{align}

From Eqs.~\eqref{eq:qutrit_p0}--\eqref{eq:qutrit_p2}, the steady-state probability current circulating around the three-level loop $\lvert 0 \rangle \to \lvert 1 \rangle \to \lvert 2 \rangle \to \lvert 0 \rangle$ is
\begin{equation}
    I_{\mathrm{cyc}} := \gamma_c^+ p_0 - \gamma_c^- p_1 = \gamma_h^- p_2 - \gamma_h^+ p_0.
    \label{eq:I_cyc_def}
\end{equation}
Substituting Eqs.~\eqref{eq:p0_sol}--\eqref{eq:p2_sol} into Eq.~\eqref{eq:I_cyc_def} yields the explicit cycle current
\begin{equation}
    I_{\mathrm{cyc}} = \frac{(\gamma_c^+ \gamma_h^- - \gamma_h^+ \gamma_c^-) + \frac{\gamma_\perp}{\beta}\bigl[\gamma_c^+ \gamma_h^- + \gamma_c^-(\gamma_h^+ + \gamma_h^-)\bigr]}{2(\gamma_c^+ + \gamma_h^+) + \gamma_c^- + \gamma_h^-}.
    \label{eq:I_cyc_explicit}
\end{equation}
The steady-state squared coherence amplitude $R_*^2$ is then fixed by $\dot{p}_1 = 0$ in Eq.~\eqref{eq:qutrit_p1}:
\begin{equation}
    2\beta R_*^2 = \Phi_0 p_1 - \Gamma_2 p_2 - I_{\mathrm{cyc}},
    \label{eq:qutrit_R2}
\end{equation}
which is strictly positive above the Hopf bifurcation threshold $\Phi_0 p_1 > \Gamma_2 p_2 + I_{\mathrm{cyc}}$.

In terms of $I_{\mathrm{cyc}}$, the steady heat currents exchanged with the cold and hot thermal baths (defined as positive into the qutrit) are $J_c = \omega_c I_{\mathrm{cyc}}$ and $J_h = -\omega_h I_{\mathrm{cyc}}$. When $I_{\mathrm{cyc}} > 0$ (refrigerator mode), heat is extracted from the cold bath ($J_c > 0$) using net work input $\JL = \omega_w I_{\mathrm{cyc}}$, giving $\mathrm{COP} = J_c / \JL = \omega_c / \omega_w$. When $I_{\mathrm{cyc}} < 0$ (heat-engine mode), heat is absorbed from the hot bath ($J_h > 0$) and converted into net work output $-\JL = \omega_w |I_{\mathrm{cyc}}|$ at efficiency $\eta = (-\JL) / J_h = \omega_w / \omega_h$. In both regimes, maintaining $R_* > 0$ requires $\Sigmaclock > 0$, enforcing the strict inequalities in Eq.~\eqref{eq:qutrit_bounds_app}.

\end{document}